# Sub-picosecond carrier relaxation in polar semiconductors driven by the coupling between cooling and trapping dynamics: fundamentals and experimental observations

Yuri D. Glinka

The Institute of Optics, University of Rochester, Rochester, New York 14627, USA
Institute of Physics, National Academy of Sciences of Ukraine, Kyiv 03028, Ukraine

E-mail: yuridglinka@yahoo.com

**Abstract**

Carrier relaxation in polar semiconductors on sub-picosecond timescales is typically attributed to carrier cooling, trapping at structural defects or impurities, Auger recombination, Auger exciton-exciton annihilation, or Auger carrier capture by defects. Despite the variety of interpretations, such short relaxation times remain a subject of debate in the field of ultrafast spectroscopy. Here, within the framework of ultrafast transient absorption (TA) spectroscopy, we examine all aspects of carrier relaxation in polar semiconductors, including thermalization and cooling, defect trapping, and recombination within the ABC model. We conclude that at high trap concentrations ($\geq 10^{20}$ $cm^{-3}$), electron relaxation on sub-picosecond timescales is determined by the coupling between their cooling and trapping dynamics. The existence of this coupling means that electron capture can occur at any energy during the cooling process, as well as at any energy within the energy band formed by the traps. The discrete nature of energy changes in such processes leads to the formation of independent (parallel) electron capture channels. Although each channel facilitates relaxation on a picosecond timescale, decay on a sub-picosecond timescale occurs through the simultaneous action of all channels. The decay time of the TA signal decreases as the number of actual capture channels increases, and, consequently, as either the excess electron energy or the electron density rises.

## 1. Introduction

Understanding and controlling the sub-picosecond relaxation dynamics of carriers in polar semiconductors are of paramount importance, both for the targeted engineering of the properties of these materials and for ultrafast optoelectronic applications, such as the generation and detection of THz radiation. Using pump-probe techniques, it was initially established in low-temperature-grown gallium arsenide (LT-GaAs) that, upon excitation by photons with energy exceeding the bandgap, hot electrons often relax with a decay-time constant of 250 - 900 fs [1 - 4]. This timescale is only slightly longer than the duration of laser pulses typically used in pump-probe experiments (50 - 200 fs) and is characteristic of carrier relaxation in noble metals. However, these times may be shorter than the characteristic electron cooling times associated with the sequential emission (cascade) of longitudinal optical (LO) phonons in polar semiconductors (the Fröhlich relaxation mechanism) [5 - 7]. Since the characteristic time for electron scattering by LO-phonons in polar semiconductors ranges from several tens to several hundred femtoseconds, the cooling dynamics of hot electrons can fall within the sub-picosecond range, provided their excess energy above the conduction band edge is not too high. Alternatively, for higher-energy electrons, the occurrence of relaxation processes on a sub-picosecond timescale appears impossible within the framework of the traditional model of carrier relaxation in polar semiconductors [8].

It is currently well established that the sub-picosecond dynamics of carriers in LT-GaAs are caused by a high concentration ($\sim 10^{20}$ $cm^{-3}$) of deep-level defects, such as arsenic antisites [1 - 4]. These defects form a quite uniform band in the middle of the bandgap, with a typical width of ~150 meV [3]. It is believed that electron trapping by such defects gives rise to sub-picosecond dynamics. However, since the cooling and trapping processes occur independently and sequentially [8], i.e., hot electrons must first cool to the band edge before being trapped, the trapping process itself cannot be the cause of the observed sub-picosecond relaxation timescale. Accordingly, the relaxation processes associated with carrier cooling and trapping must be coupled in a specific way, rather than proceeding sequentially.

Somewhat later, similar sub-picosecond carrier relaxation was observed in numerous polar semiconductor systems, including 2D semiconductors such as transition metal dichalcogenides (TMDs). Decay times of ~60, 750, 600, 800, and 650 fs were observed in layered 2H-$MoS_2$ [9], Mn-doped $Bi_2Se_3$ thin films [10], monolayer and multilayer $MoS_2$ [11], monolayer $MoSe_2$ [12], and atomically thin $WS_2$ [13], respectively. In addition to the relaxation mechanisms mentioned above, alternative mechanisms based on many-body interactions, such as Auger recombination, Auger-type exciton-exciton annihilation and Auger-type carrier capture by defects, have been proposed to explain the sub-picosecond carrier relaxation in these materials [14 - 17]. The applicability of such Auger-type mechanisms to TMDs appears questionable, given that they were originally proposed to describe non-radiative recombination in optoelectronic devices at high carrier densities ($\geq 10^{19}$ $cm^{-3}$) within the framework of the ABC model [18 - 23]. Furthermore, the manifestation of Auger-type mechanisms in carrier relaxation is a characteristic feature of low-dimensional semiconductor systems with strong 3D spatial confinement, such as quantum dots (QDs) [8, 24 - 26]. Thus, the high intrinsic carrier mobility in TMD monolayers [27, 28], the enhanced Coulomb interaction within them [29 - 32], and the confinement of carriers exclusively in the vertical direction provide no grounds to expect the manifestation of Auger-type effects in pump-probe experiments on these materials at moderate carrier densities ($<10^{19}$ $cm^{-3}$) [33].

This is particularly relevant to the transient absorption (TA) spectroscopy of semiconductors [34], specifically regarding the negative contribution arising from absorption bleaching (AB) [33 - 35]. Nevertheless, despite the limitations mentioned on Auger-type processes in TMDs, a quadratic dependence on exciton density has been theoretically predicted, both for the decay channel associated with Auger-type exciton-exciton annihilation and for the rate of this process as driven by electron trapping at defects [14 - 17]. However, such a quadratic dependence contradicts the experimental fact that the amplitude of the AB signal associated with exciton-exciton annihilation in $MoS_2$ depends linearly or sub-linearly on the pump power [16, 17]. Moreover, the sub-linear dependence of the AB signal on pump-excited carrier density is most characteristic of 2D semiconductors [7, 17, 34, 36]. Consequently, the quadratic dependence of the AB signal amplitude on the pump power cannot serve as a criterion for the occurrence of Auger-type processes. This conclusion is also consistent with the fact that the exponent in this power-law dependence varies with the trap concentration [10]. Thus, these experimental results indicate that the mechanism of carrier relaxation in 2D semiconductors in the sub-picosecond range remains unclear. In any case, regardless of whether Auger-type effects contribute to this relaxation dynamics, electron cooling and trapping remain key factors in the process.

Accounting for the coupling between these two dynamics in low-dimensional layered polar semiconductors (including 2D semiconductors) requires a high concentration of traps. It is believed that in such materials, this property is attributable to a very high surface-to-volume ratio. Consequently, the presence of traps is associated with extended defects, such as interfaces and layer boundaries [37, 38]. Accordingly, a characteristic feature of such materials is a set of surface trap levels forming an energy band with a width comparable to that of the trap band in LT-GaAs.

Moreover, in such low-dimensional layered semiconductors, the mean free path of photoexcited carriers significantly exceeds their thickness [39, 40]. Accordingly, strong vertical confinement of carriers is accompanied by a high propensity for scattering, collisions, and trapping by potential fluctuations arising from the surface disorder potential [33]. This type of coherent interactions in the sub-picosecond range has been demonstrated for GaAs-based quantum wells using optical 2D Fourier transform spectroscopy [41, 42]. However, apart from coherent effects, the dynamics of carriers at the surface are usually considered within the framework of the surface recombination velocity concept [43]. Typical surface recombination times range from a few picoseconds to a few microseconds, depending on the semiconductor type, its thickness, and the surface quality [44]. Thus, carrier relaxation on sub-picosecond timescales in such systems cannot be attributed to surface recombination per se. Alternatively, the relaxation of high-energy electrons additionally excited during collisions with boundaries via the inverse-bremsstrahlung absorption mechanism can occur on timescales characteristic of noble metals ($\leq 1$ ps) [6, 7, 33, 34].

In this topical review, we summarize the most common experimental results concerning sub-picosecond carrier relaxation in a range of polar semiconductor systems. We examine all aspects of carrier relaxation observed via ultrafast TA spectroscopy in polar semiconductors, including carrier system thermalization, the Fröhlich-type cooling mechanism, carrier trapping dynamics, and recombination within the framework of the ABC model. Our analysis shows that, at sufficiently high concentrations of trapping centers ($\geq 10^{20}$ $cm^{-3}$), the sub-picosecond timescale of carrier relaxation is determined by the coupling between cooling and trapping processes. The existence of a coupling means that electron capture can occur at any energy during the cooling process, as well as at any energy within the energy band formed by the traps. The discrete nature of energy changes in such processes leads to the formation of independent (parallel) electron capture channels. Although each channel is characterized by picosecond relaxation dynamics, the AB signal can exhibit sub-picosecond decay when all capture channels act simultaneously. The resulting decay time of electrons decreases to the sub-picosecond range as the number of active capture channels increases and, consequently, as either the excess electron energy above the conduction band edge or the electron density rises. This behavior is the opposite of what would be expected if the cooling and trapping processes were considered sequentially and independently [8]. Nevertheless, this unusual trend was observed in layered 2H-$MoS_2$ using time-resolved two-photon photoemission spectroscopy [9], as well as in pump-probe reflectivity experiments on Mn-doped $Bi_2Se_3$ thin films [10]. Although in the latter case the dependence on carrier density resembles a characteristic feature of an Auger-type process, it reflects the coupling between cooling and trapping dynamics, since this trend can be reversed by decreasing the trap concentration.

Thus, the reduction of the AB-signal decay time to the sub-picosecond range, observed upon increasing the excess electron energy or the electron density, can be regarded as a characteristic sign of the coupling between electron cooling and trapping dynamics. This approach can also be used to describe the ultrafast relaxation of carriers in 2D semiconductors and heterostructures based on them, by considering the extended nature of surface traps in these materials.

## 2. Basic concepts of ultrafast TA spectroscopy of polar semiconductors

To discuss sub-picosecond carrier dynamics in polar semiconductors, we begin with a brief overview of the fundamentals of ultrafast TA spectroscopy in such materials. Overall, this type of pump-probe technique makes it possible to investigate the relaxation of pump-excited carriers in polar semiconductors over a wide spectral range [33 - 35]. The initial excitation of such semiconductors by an ultrashort laser pulse leads to the formation of an electron-hole plasma. Since electron-hole plasma is electrically neutral, it consequently does not alter the optical properties of the semiconductor [33, 34]. Accordingly, the initial rise of the TA signal reflects the thermalization of the electron-hole plasma driven by electron-electron and hole-hole interactions. The separate interactions of electrons and holes and their spatial separation determine their actual temperatures within the Fermi-Dirac distribution. The corresponding electron density ($n$) dynamics can be described by the following rate equation [23]:

$$\frac{dn}{dt} = G - (\tau_{e-e})^{-1} n , \tag{1}$$

where G is the generation rate of pump-excited electrons (in units of $cm^{-3}s^{-1}$) and $(\tau_{e-e})^{-1}$ is the electron-electron scattering rate with $\tau_{e-e}$ being the effective time of electron-electron interaction [5 - 7]. Accordingly, the solution to Eq. (1) has the form [23]:

$$n_0(t) = \frac{G}{(\tau_{e-e})^{-1}} \left( 1 - e^{-\frac{t}{\tau_R}} \right) , \tag{2}$$

where $\tau_R = \tau_{e-e}$ is the corresponding rise-time constant of the TA signal, which tracks the increase in the density of thermalized electrons, $n_0(t)$. The density of thermalized holes $p_0(t)$ arising from hole-hole scattering can be expressed in an analogous manner. Since the effective mass of holes typically significantly exceeds that of electrons ($m_h^* \gg m_e^*$) (i.e., according to the effective mass approximation [45], the conduction band parabola is considerably narrower than the valence band parabola) electron dynamics usually dominate [34]. These densities determine the initial density of thermalized carriers at their actual temperatures.

The subsequent decay of the TA signal, driven by the relaxation of thermalized carriers, can be observed via three physical phenomena. The first phenomenon is associated with bandfilling and is responsible for pump-induced transmission or absorption bleaching (also known as Burstein-Moss shift or Pauli blocking) [34, 36, 46 - 48]. The corresponding negative contribution to the TA spectra reflects the cooling dynamics of carriers within the framework of the Fermi-Dirac distribution. Thus, the AB signal accurately tracks all details of the ultrafast (down to the sub-picosecond range) carrier relaxation preceding recombination, including carrier cooling due to the cascade emission of LO-phonons, as well as their trapping by structural defects or impurities. Moreover, the AB signal can be used to monitor the profile of the trap band and the dynamics within it, provided that the probing is performed in an energy range below the bandgap, which corresponds to the selective excitation of electrons directly from the valence band into trap states [49, 50].

The second phenomenon is associated with the shrinkage (renormalization) of the bandgap and contributes to the TA spectrum with a positive amplitude [34, 36, 46, 47]. This effect reflects a slight shift of the conduction band toward lower energies, caused by all the pump-excited carriers, which leads to the emergence of new unoccupied states within the bandgap. Due to the integral nature of this effect, it is less suitable for analyzing the sub-picosecond relaxation dynamics of carriers. Other electronic states within the bandgap of polar semiconductors, associated with structural defects or impurities, can also influence carrier relaxation dynamics. In this case, the positive contribution to the TA spectrum is associated with the release of electrons from traps into delocalized states within the conduction band (detrapping). This process becomes possible because defects lift the constraint imposed by the law of conservation of momentum on optical transitions [45]. However, such a process must inevitably be characterized by a certain delay, associated with the filling of trap states by pump-excited carriers. Since this delay is typically $\geq 1$ ps [8], this contribution is also unsuitable for analyzing sub-picosecond carrier relaxation dynamics.

Finally, a third phenomenon that also contributes to the positive-amplitude TA signal is associated with free-carrier absorption (FCA) [33, 34, 45 - 47], as well as the inverse-bremsstrahlung type FCA [7, 33, 34]. However, at pump-excited carrier densities typical of TA spectroscopy of polar semiconductors, FCA (Drude absorption) contributes to the TA spectrum in the mid-IR range [34, 45]. Consequently, this phenomenon is unsuitable for characterizing the sub-picosecond dynamics of carriers when probing in the near-IR and Vis spectral ranges. Although FCA driven by the inverse-bremsstrahlung mechanism can be observed even in the Vis range, it occurs exclusively at high pump powers and, consequently, may be accompanied by other uncontrolled effects [33, 34]. Accordingly, this contribution to the TA signal is also less suitable for monitoring sub-picosecond carrier relaxation, although decay times on the order of 1.0 picosecond have been observed [7].

Thus, the AB signal represents the most sensitive response for monitoring sub-picosecond carrier relaxation in polar semiconductors when probing in the near-IR and Vis ranges. This contribution consists of two decaying components reflecting the energy loss of carriers (their cooling) and the decrease in carrier density. These two components can theoretically be considered as solutions to two systems of rate equations that are coupled to each other, albeit not within each individual equation [17 - 22].

The rate equations for carrier energy ($E$) account for the temporal distribution of carriers across energy levels (Fermi-Dirac distribution) at a fixed carrier density. Since, according to Beer's law, the absorption coefficient $\alpha$ relates to optical density $OD \equiv I_0 (1 - R)/I_T$ as $\alpha = (1/d) \times OD$ , where $I_0$ and $I_T$ are the incident and transmitted light intensities, respectively, $R$ is the reflectance, and $d$ is the sample thickness [6, 34, 36], the AB signal is negative and proportional to the Fermi-Dirac distribution for electrons and holes as follows [34, 36, 46, 48]:

$$\Delta OD^{AB}(E) = d\Delta\alpha = -a_0[f_e(E) + f_h(E)]d, \tag{3}$$

where $\Delta\alpha = \alpha - \alpha_0$, and where $\alpha = \alpha_0[1 - f_e(E) - f_h(E)]$ and $\alpha_0$ are the absorption coefficients with and without pumping, respectively, and

$$f_e(E) = \frac{1}{\exp\left[\frac{h\nu_{probe} - (E_g + E_F)}{k_B T_e}\right] + 1} \tag{4}$$

and

$$f_h(E) = \frac{1}{\exp\left[\frac{h\nu_{probe} + E_F}{k_B T_h}\right] + 1} \tag{5}$$

are the Fermi-Dirac occupancy factors for electrons and holes, respectively, with Fermi energy $E_F = \frac{h^2}{8\pi^2 m_e}(3\pi^2 n)^{2/3}$ measured from the top of the valence band. Since $\alpha_0$ is proportional to the density of states $[g(E)]$ [45], Eq. (3) can be rewritten as follows:

$$\Delta OD^{AB}(E, n) \propto -f_{e,h}(E)g(E) \propto -n^{\frac{1}{6}}. \tag{6}$$

As noted in the Introduction, such a sublinear dependence of the AB signal on the carrier density is most characteristic of 2D semiconductors [7, 34, 36]. Equation (6) also confirms the existence of a twofold contribution to the AB signal, associated with a decrease in both carrier energy and carrier density.

The rate equations for the density of pump-excited carriers describe how the total carrier density at equilibrium decreases over time due to their radiative and non-radiative recombination (ABC model) [18 - 23],

$$\frac{dn}{dt} = G - (An + Bn^2 + Cn^3) , \tag{7}$$

where A, B, and C are the rate constants of defect-mediated non-radiative recombination [Shockley–Read–Hall (SRH) process], radiative recombination, and non-radiative Auger-type recombination with the following dimensions of the constants: $s^{-1}$, $cm^3s^{-1}$, and $cm^6s^{-1}$, respectively. According to Eq. (6), the solution to Eq. (7) contributes to the response $\Delta OD^{AB}(n)$ and depends on the density of pump-excited carriers and the concentration of traps, as well as on the specifics of carrier spatial confinement. The summation of recombination rates in Eq. (7) implies that all contributing processes are independent (parallel) and proceed simultaneously. Accordingly, the total decay time constant accounts for both radiative and non-radiative recombination times and can be expressed in the standard form as follows [45]:

$$\frac{1}{\tau_{tot}} = \frac{1}{\tau_r} + \frac{1}{C\tau_{nr}} \ , \tag{8}$$

where within the framework of the ABC model,

$$\frac{1}{\tau_r} = Bn \tag{9}$$

and

$$\frac{1}{\tau_{nr}} = (A + Cn^2) \ . \tag{10}$$

It is important that the total time in Eq. (8) is usually shorter than the shortest of the individual time values that comprise it. Such behavior is characteristic of parallel processes, whereas the direct summation of relaxation times applies to sequential processes. As will be shown below, this discrepancy is of critical importance for describing the dynamics of sub-picosecond carrier relaxation in systems with a high concentration of traps.

Consequently, for the numerical modeling of AB contribution to TA spectra, it is necessary to utilize solutions to both systems of rate equations (with respect to $E$ and $n$). However, since non-radiative recombination via the SRH mechanism involves the capture of carriers by defects, the capture process is not explicitly distinguished in the ABC model. The reason for this is that the ABC model was developed to describe carrier dynamics in light-emitting diodes (LEDs) based on data regarding internal quantum efficiency (IQE) and photoluminescence yield (PLY). Both methods characterize the LED under conditions where recombining electrons and holes populate the edges of the conduction and valence bands in a state of equilibrium. Consequently, trapping dynamics are accounted for within the SRH process, whereas the dynamics of non-equilibrium carriers are completely ignored. Accordingly, the ABC model can be applied in TA spectroscopy of polar semiconductors only to describe the final stage of carrier relaxation (recombination).

Despite a number of attempts to revise the ABC model [19 - 22, 50] and refine the general picture of relaxation [11 - 17] by accounting for electron trapping at defects and the dynamics of non-equilibrium carriers, the best approximation remains representing the AB signal as the sum of two contributions reflecting changes in the energy and density of carriers:

$$\Delta OD^{AB}(E,n) = a_1 \Delta OD^{AB}(E) + a_2 \Delta OD^{AB}(n) \ , \tag{11}$$

where $a_i$ are the fractional contribution coefficients. This sum is strictly defined in the case of radiative recombination (the rate constant B in the ABC model), since the radiative recombination of mobile (hot) quasiparticles is always forbidden by the requirement of momentum conservation [45]. As a result, these two contributions are separated, since carriers must first cool down to the band edges before radiative recombination occurs. Such behavior leads to a two-stage decay, which can be described in terms of fast- and slow-decaying components. However, two-stage decay may also be a consequence of carrier cooling itself, if an LO-phonon bottleneck effect occurs [51 - 61].

In the case of SRH-type non-radiative recombination (the rate constant A in the ABC model), a two-stage relaxation process can also be distinguished if the carrier cooling and trapping processes are considered jointly. This approach appears justified, since the characteristic timescales of both processes contributing to the fast-decaying component of the AB signal are comparable [8]. Thus, the overall relaxation dynamics are two-stage in nature, since these timescales are significantly shorter than the non-radiative recombination time. This trend implies that Eq. (11) also describes the additive effect of carrier cooling and trapping, which precedes the decrease in the carrier density due to non-radiative recombination. As noted in the introduction, at typical carrier densities generated by pumping in low-dimensional layered polar semiconductors, the contribution of non-radiative recombination driven by the Auger-type process (rate constant C in the ABC model) to the AB signal is expected to be negligibly small.

Since the AB signal exhibited the characteristic two-stage nature of carrier relaxation in most cases, a phenomenological biexponential dependence was originally proposed to describe the relaxation dynamics, accounting for both carrier energy loss and the decrease in carrier density [62]:

$$\Delta OD^{AB} = -H \left(1 - e^{-\frac{t}{\tau_R}}\right) \left(a_1 e^{-\frac{t}{\tau_{D_{fast}}}} + a_2 e^{-\frac{t}{\tau_{D_{slow}}}}\right) , \tag{12}$$

where $H$ is the Heaviside step function that accounts for the pump-probe cross-correlation time, and $\tau_{D_{fast}}$ and $\tau_{D_{slow}}$ are the decay-time constants of the fast- and slow-decaying components, respectively.

Despite the apparent simplicity of the models and the two-stage approach to describing carrier relaxation in low-dimensional layered polar semiconductors, the actual dynamics prove to be complex, as some of these effects may be coupled or manifest simultaneously. Even when it is possible to isolate the fast-decaying component of the AB signal, the mechanisms governing carrier relaxation on sub-picosecond timescales remain not fully understood.

## 3. Examples of sub-picosecond carrier relaxation in polar semiconductors

Figure 1 shows examples of carrier relaxation on sub-picosecond timescales observed in bulk and 2D polar semiconductor systems using various versions of the pump-probe techniques. The decay-time constant of the fast-decaying component is typically a few hundred femtoseconds but, in some cases, increases to a few picoseconds as the carrier density rises [1 - 4, 9 - 13]. It is noteworthy that sub-picosecond relaxation was observed primarily at moderate carrier densities ($<10^{19}$ $cm^{-3}$). This behavior is attributed either to carrier cooling or to carrier trapping, even though these processes occur sequentially [8]. The increase in the decay-time constant beyond the sub-picosecond range with increasing carrier density is attributed to screening and bandfilling effects [6, 8, 12, 13]. However, this trend regarding carrier density may reverse as the trap concentration increases to $\sim 10^{20}$ $cm^{-3}$, as demonstrated for Mn-doped $Bi_2Se_3$ films (Fig. 1) [10]. The latter behavior resembles Auger-type processes, in which the carrier relaxation time typically decreases monotonically as the carrier density increases [14, 15]. However, the moderate range of carrier densities, as well as the fact that this effect is governed by a high concentration of traps, are inconsistent with traditional Auger-type dynamics.

Overall, such experimental observations clearly indicate that the manifestation of sub-picosecond carrier relaxation dynamics in pump-probe experiments depends significantly on the density of pump-excited carriers and the concentration of traps. Moreover, this type of ultrafast carrier relaxation is observed in both bulk and 2D polar semiconductors, indicating the universal nature of these dynamics, regardless of the system's dimensionality. At low trap concentrations, the relaxation dynamics of carriers as their density increases exhibit a trend opposite to that predicted for Auger-type processes.

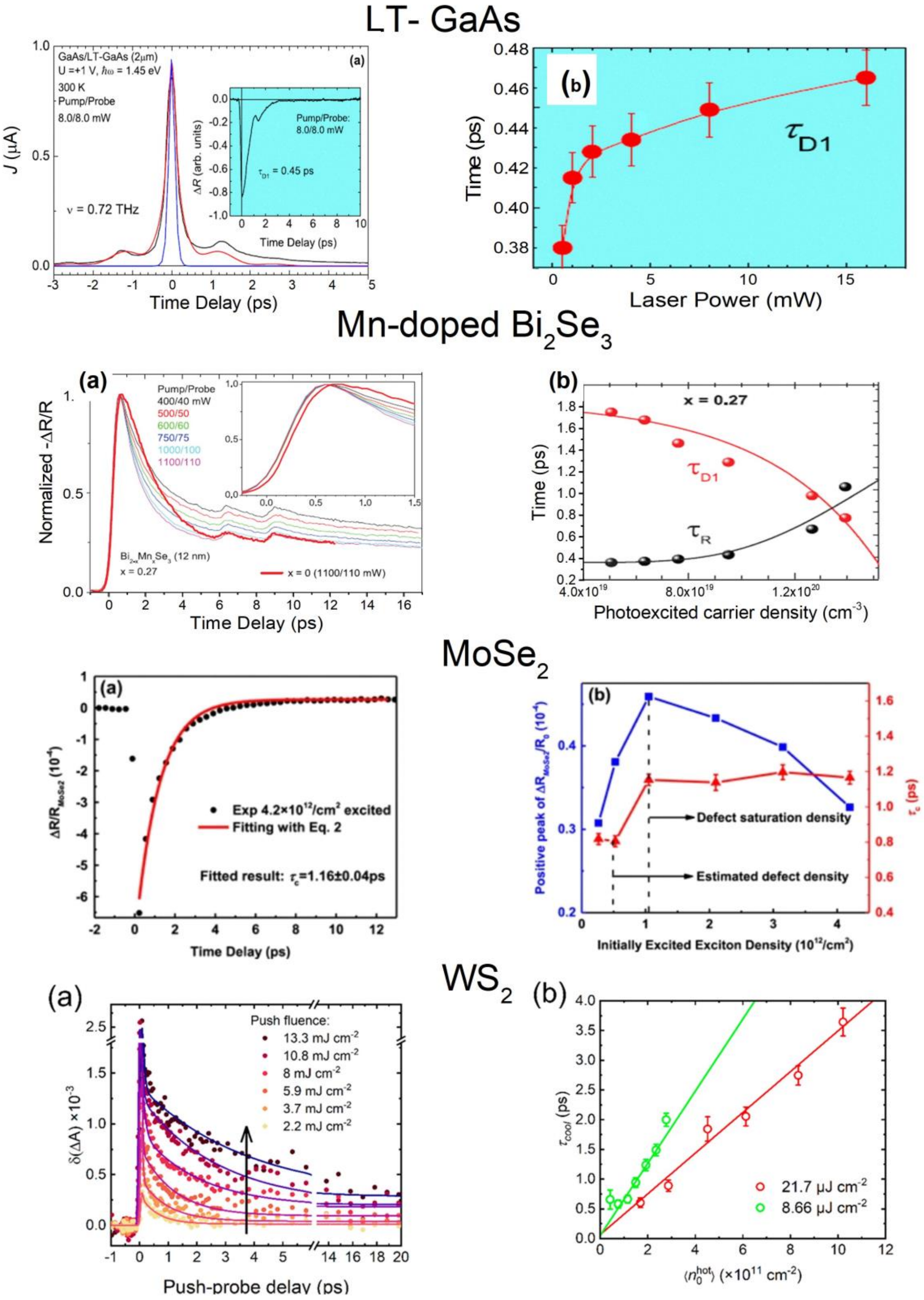

**Figure 1.** (a) and (b) Pump-probe traces and the corresponding dependencies of the initial carrier relaxation time (fast-decaying component) on the density of pump-excited electrons in LT-GaAs (Reprinted with permission from [2]. Copyright (2008) American Physical Society), Mn-doped $Bi_2Se_3$ (Reproduced from [10]. © IOP Publishing Ltd. All rights reserved), $MoSe_2$ (Reproduced from [12]. CC BY 4.0), and $WS_2$ (Reproduced from [13]. CC BY 4.0), as indicated. For LT-GaAs, the simultaneously measured photocurrent autocorrelation signal is also shown.

Conversely, as the trap concentration increases, the relaxation of carriers with increasing their density exhibits behavior characteristic of Auger-type processes. However, this type of relaxation is observed at moderate densities of pump-excited carriers, significantly lower than those at which Auger-type effects typically manifest. All these facts indicate that in polar semiconductors with a high concentration of traps, an alternative mechanism of sub-picosecond carrier relaxation, distinct from Auger-type processes, comes into play. Such mechanism considers a coupling between the cooling dynamics of carriers and their trapping dynamics. This behavior is expected to have a significant impact on the relaxation dynamics of carriers in low-dimensional layered semiconductors, a consequence of the high concentration of surface trapping centers that arises from an extremely large surface-to-volume ratio.

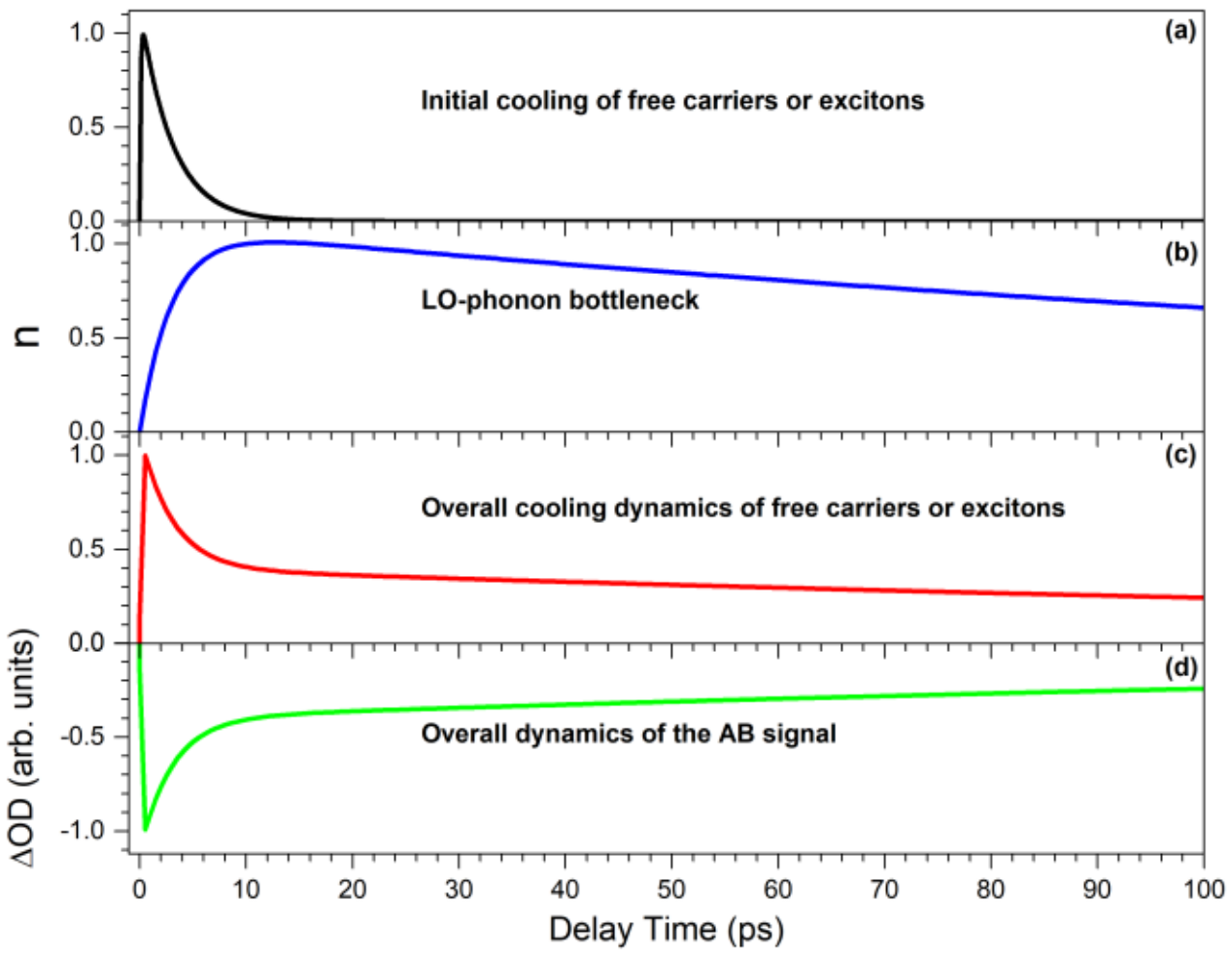

**Figure 2.** Modeled normalized temporal dynamics of free carriers or excitons, including their initial cooling [Eq. (17)] (a), the LO-phonon bottleneck effect [Eq. (22)] (b), the overall cooling dynamics [Eqs. (17) and (22)] (c), and the combined contribution of these effects to the AB signal [Eqs. (19) and (23)] (d).

## 4. Hot carrier cooling and carrier trapping dynamics in polar semiconductors and their coupling

In the traditional model of carrier relaxation in polar semiconductors, carrier cooling and trapping processes are treated separately, as two sequential processes occurring on timescales of less than one picosecond and 1 - 2 picoseconds, respectively [8]. The coupling between these two relaxation processes implies that hot carriers, regardless of their energy, can be trapped by structural defects or impurities within the energy band they form [63, 64]. The strength of this coupling is expected to be determined by a number of factors, such as the concentration of traps, the energy width and profile of the band they form, the density of pump-excited carriers and their excess energy relative to the band edges, as well as the strength of the carrier-phonon coupling, and the energy of LO-phonons. Moreover, in 2D semiconductors, such as TMDs and perovskites, this coupling can be significantly enhanced due to weakened dielectric screening (strengthened Coulomb interaction) and a high concentration of surface traps [29 - 32, 63 - 65]. All aspects of cooling and trapping processes and their coupling will be considered below.

### *4.1. Hot carrier cooling dynamics*

As noted in Section 2, electron dynamics dominate the TA spectra of most polar semiconductors. In this case, the excess energy of electrons excited by the pump radiation can be represented as follows:

$$E = h\nu - E_g, \tag{13}$$

where $\nu$ is the frequency of the pump photon, $h$ is the Planck's constant and $E_g$ is the bandgap width. The subsequent cooling of hot electrons or excitons (if any) occurs via the emission of LO-phonon cascade (the Fröhlich interaction mechanism) [6, 7, 23, 66 - 74]. Thus, the overall dynamics of carrier thermalization and their subsequent cooling to an equilibrium state leads to the accumulation of electrons and holes near the edges of the conduction and valence bands, respectively. Within the framework of the traditional approach to describing carrier relaxation in polar semiconductors, this equilibrium state of the carriers persists until the moment of their radiative or non-radiative recombination [8, 45].

The corresponding system of two rate equations includes Eq. (1) and the following equation:

$$\frac{dn_0}{dt} = -R_{cool} n_0 \,, \tag{14}$$

where

$$R_{cool} = \mathrm{K}^{-1} (\tau_{e-LO})^{-1} \tag{15}$$

is the rate of electron cooling with $\tau_{e-LO}$ being the effective time of electron-LO-phonon scattering [5 - 7] and

$$\mathrm{K} = \frac{h\nu - E_g}{h\nu_{LO}} \tag{16}$$

representing the total number of sequential scattering events by LO-phonons with energy $h\nu_{LO}$ [23]. This approach is applicable to both hot electrons and hot excitons, since the process of their cooling is typically considered within the framework of the same Fermi-Dirac distribution [34, 74]. Regardless of whether electrons or excitons participate in the process, the solutions to this system of rate equations are analogous. Here, we present a solution only for conduction-band electrons:

$$n(t) = n_0 e^{-\frac{t}{\tau_{D_{fast}}}} = \frac{G}{(\tau_{e-e})^{-1}} \left(1 - e^{-\frac{t}{\tau_{e-e}}}\right) e^{-\frac{t}{\tau_{D_{fast}}}} \,, \tag{17}$$

where

$$\tau_{D_{fast}} = \tau_{e-LO} + \tau_{e-LO} + \tau_{e-LO} + \cdots = \mathrm{K}\tau_{e-LO} \tag{18}$$

is the decay-time constant characterizing the fast-decaying component and representing the sum of the times of $\mathrm{K}$ successive scattering events in a cascade of LO-phonons [Fig. 2(a)]. As noted in Section 2, the additivity of the decay-time constant is characteristic of sequential processes, in contrast to parallel processes, where determining the overall relaxation time requires summing the rates. According to Eqs. (6) and (11), the latter solution [Eq. (17)] reflects the dynamics of electron occupancy within the framework of the Fermi-Dirac distribution, including the Pauli blocking effect [7, 34, 68]. Consequently, the carrier-energy-dependent AB contribution has the following form:

$$\Delta OD^{AB}(E) \propto -\frac{G}{(\tau_{e-e})^{-1}} \left(1 - e^{-\frac{t}{\tau_{e-e}}}\right) e^{-\frac{t}{\tau_{D_{fast}}}} \,. \tag{19}$$

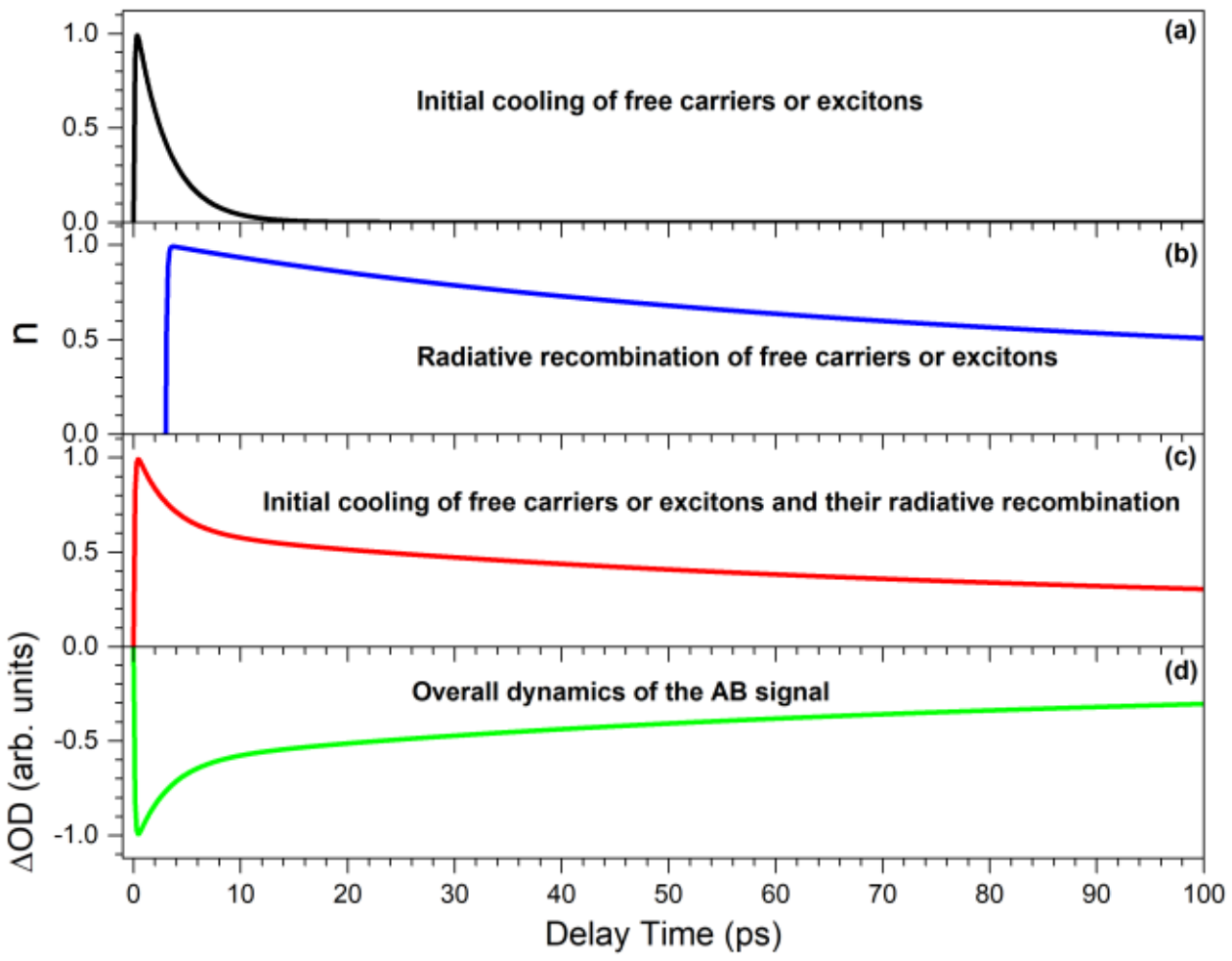

**Figure 3.** Modeled normalized temporal dynamics of free carriers or excitons, including their initial cooling [Eq. (17)] (a), the radiative recombination of carriers or excitons [Eq. (25)] (b), the overall cooling and radiative recombination dynamics [Eqs. (17) and (25)] (c), as well as the combined contribution of these effects to the AB signal [Eqs. (19) and (26)] (d).

The form of Eq. (19) is identical to the originally proposed phenomenological dependence [Eq. (12)] and is typical for describing rise and decay dynamics in ultrafast spectroscopy. It is important that, when considering the dynamics of electron population, their total density remains constant. In contrast, the decay-time constant is a function of $\mathrm{K}$ and $\tau_{e-LO}$, thus being entirely determined by the excess electron energy and the LO-phonon energy. Since $\tau_{e-LO}$ typically ranges from several tens to several hundred femtoseconds [5 - 7], the carrier cooling dynamics can fall within the sub-picosecond range, provided that the excess electron energy is not excessively high [Fig. 2(a)].

### *4.2. LO-phonon bottleneck effect on carrier cooling dynamics*

If the density of pump-excited electrons increases and the electron-phonon interaction is sufficiently strong, a special case may be observed in the carrier cooling dynamics in polar semiconductors. This effect leads to the emergence of a slow-decaying component in the AB signal. Despite numerous interpretations [51 - 61], this effect is most likely due to an LO-phonon bottleneck. Specifically, since LO-phonon decay typically involves acoustic phonons (Klemens-Ridley anharmonic three-phonon decay channels), the relaxation process can be slowed down if the rate of LO-phonon emission by hot electrons significantly exceeds the LO-phonon decay rate [36, 52, 58, 75].

Such behavior is typically interpreted as bandgap renormalization in polar semiconductors within the framework of the Fröhlich polaron model [75 - 77]. This process appears as a local increase in the lattice temperature with increasing electron density and enables electrons to reabsorb LO-phonons, thus significantly slowing down their relaxation dynamics [51 - 61, 75]. Thus, a non-equilibrium electron population slows down the initial rapid cooling of electrons toward the bottom of the conduction band, keeping them in higher-energy states and thereby significantly affecting their subsequent recombination, since less probable phonon-assisted radiative transitions (anti-Stokes transitions) become possible.

In the framework of the Fröhlich polaron model [75, 76], the corresponding blue shift of the conduction band absorption edge can be expressed as follows:

$$E_g^{BGR} = E_g - \frac{1}{2} h\nu_{LO} (\langle\alpha_e\rangle + \langle\alpha_h\rangle) \times \left[\coth\left(\frac{h\nu_{LO}}{2k_B(T_b - T)}\right) - 1\right], \tag{20}$$

where $\langle\alpha_e\rangle$ and $\langle\alpha_h\rangle$ characterizes the strengths of the electron-phonon and hole-phonon interaction, respectively, $T$ is the lattice equilibrium temperature, while $T_b$ ($\gg T$) denotes the temperature at which the LO-phonon bottleneck effect occurs. Assuming $\langle\alpha\rangle = \langle\alpha_e\rangle = \langle\alpha_h\rangle$, the total number of scattering events for an electron by LO-phonons becomes very large, namely:

$$\mathrm{K} = \frac{h\nu - E_g^{BGR}}{h\nu_{LO}} = \frac{h\nu - E_g}{h\nu_{LO}} + \langle\alpha\rangle \left[\coth\left(\frac{h\nu_{LO}}{2k_B(T_b - T)}\right) - 1\right], \tag{21}$$

since it increases continuously, as long as the condition $T_b \gg T$ holds for any realistic values of $T_b$ (400 - 600 K). Consequently, in addition to the initial rapid cooling of electrons [Fig. 2(a)], the slow-decaying component of electron relaxation emerges, which is entirely determined by the effective temperature of the non-equilibrium electron population [Fig. 2(b)].

Such behavior indicates that the number of sequential acts of emission and reabsorption of LO-phonons becomes very large, thereby significantly slowing down the relaxation dynamics of electrons as their density increases. Consequently, the decay-time constant of the fast-decaying component becomes somewhat shorter, while fully determining the rise-time constant of the slow-decaying component [Fig. 2(b)]. Such behavior appears justified, since the cooling rate of hot electrons is expected to be opposite to the growth rate of the nonequilibrium LO-phonon population [51].

Accordingly, Eq. (17) can be modified to account for the LO-phonon bottleneck effect as follows:

$$n(t) = \frac{G}{(\tau_{e-e})^{-1}} \left(1 - e^{-\frac{t}{\tau_{e-e}}}\right) \left(1 - e^{-\frac{t}{\tau_{D_{fast}}}}\right) e^{-\frac{t}{\tau_{D_{slow}}}}, \tag{22}$$

where the factor $\left(1 - e^{-\frac{t}{\tau_{e-e}}}\right)$ can be approximated by unity, since $\tau_{e-e} \ll \tau_{D_{fast}}$ and where $\tau_{D_{slow}} = \mathrm{K}\tau_{e-LO}$ is the corresponding decay-time constant, which coincides with $\tau_{D_{fast}}$, but describes slow dynamics governed by LO-phonon bottleneck since in this case the value of $\mathrm{K}$ is significantly larger.

The corresponding AB signal can be expressed as follows:

$$\Delta OD_{Bottleneck}^{AB}(E) \propto -\frac{G}{(\tau_{e-e})^{-1}} \left(1 - e^{-\frac{t}{\tau_{D_{fast}}}}\right) e^{-\frac{t}{\tau_{D_{slow}}}}. \tag{23}$$

The combined effect, including electron cooling and LO-phonon bottleneck, is presented in Fig. 2(c) [Eqs. (17) and (22)], whereas Fig. 2(d) shows the total AB signal [Eqs. (19) and (23)].

### *4.3. Radiative carrier recombination.*

Another source of the slow-decaying component, which typically contributes to the AB signal in polar semiconductors, is associated with the decrease in the density of pump-excited carriers due to either radiative or non-radiative recombination [Eq. (11)]. Radiative recombination (the rate constant B in the ABC model) is a key issue in the development of high-efficiency LEDs [18 - 22]. The characteristic time of this process is determined by the overlap integral of the electronic wave functions in the initial and final states [45, 78] and, as a rule, significantly exceeds the initial cooling time of hot carriers [18 - 23]. As noted in Section 2, since the process of radiative recombination is governed by a selection rule requiring the simultaneous conservation of energy and momentum during optical transitions, radiative recombination of carriers occurs after they have cooled and occupied states near the edges of the energy bands [Fig. 3(a) and (b)].

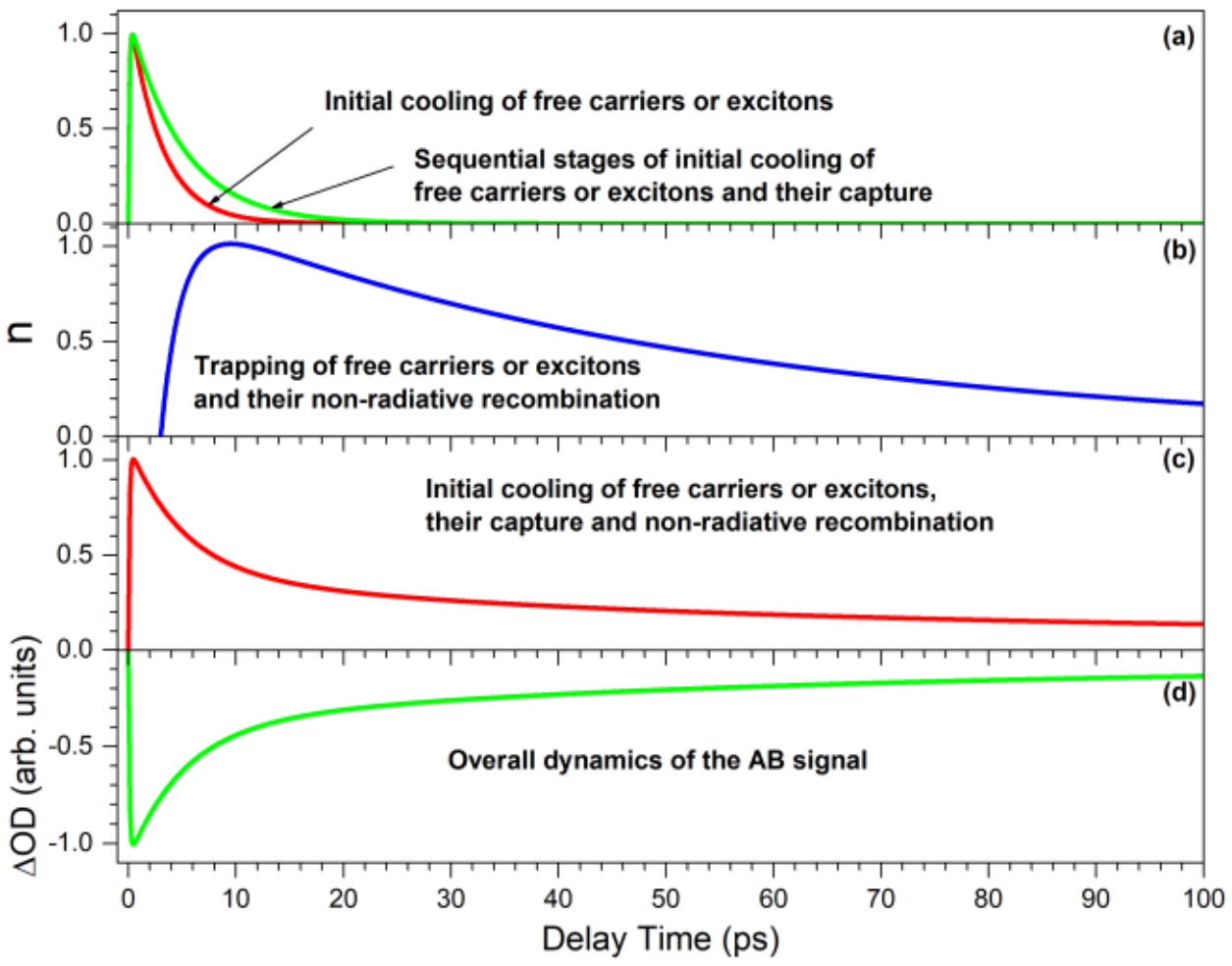

**Figure 4.** Modeled normalized temporal dynamics of free carriers or excitons, including their initial cooling [Eq. (17)] and the sequential stages of cooling and trapping [Eq. (29)] (a), trapping and non-radiative recombination of carriers or excitons [Eq. (34)] (b), the overall cooling and defect-mediated non-radiative recombination of free carriers or excitons [Eqs. (29) and (34)] (c), and the combined contribution of these effects to the AB signal [Eqs. (31) and (35)] (d).

In general, the radiative recombination process is described by second-order kinetics, the rate of which is proportional to the product of the electron and hole densities ($np = n^2$). According to Eq. (9), the radiative recombination rate is $(\tau_r)^{-1} = \mathrm{B}n$, and, consequently, the corresponding rate equation is as follows:

$$\frac{dn}{dt} = -(\tau_r)^{-1}p = -Bn^2 \,. \tag{24}$$

The solution to Eq. (24) takes the following form:

$$n(t) = \frac{1}{\frac{1}{n_0} + \frac{\left(t-\tau_{D_{fast}}\right)}{\tau_{D_{slow}}}} = \frac{1}{\frac{1}{\frac{G}{(\tau_{e-e})^{-1}}\left(1-e^{-\frac{t}{\tau_R}}\right)} + \frac{\left(t-\tau_{D_{fast}}\right)}{\tau_{D_{slow}}}} \,, \tag{25}$$

wherein, to satisfy the selection rules for radiative recombination transitions, the integration was performed over the interval from $\tau_{D_{fast}}$ defined in Eq. (18) to $t$ and $\tau_{D_{slow}} = (Bn)^{-1} = \tau_r$ is the decay-time constant for radiative recombination defined in Eq. (8). However, the signal rise-time constant is now equal to $\tau_R = \tau_{e-LO}$. i.e., the signal begins to rise at the very moment when the last scattering event involving LO-phonons is completed [Fig. 3(b)]. Thus, the overall dynamics of the pump-excited carriers are, in this case, determined by the sum of two processes described by Eqs. (17) and (25) [Fig. 3(c)].

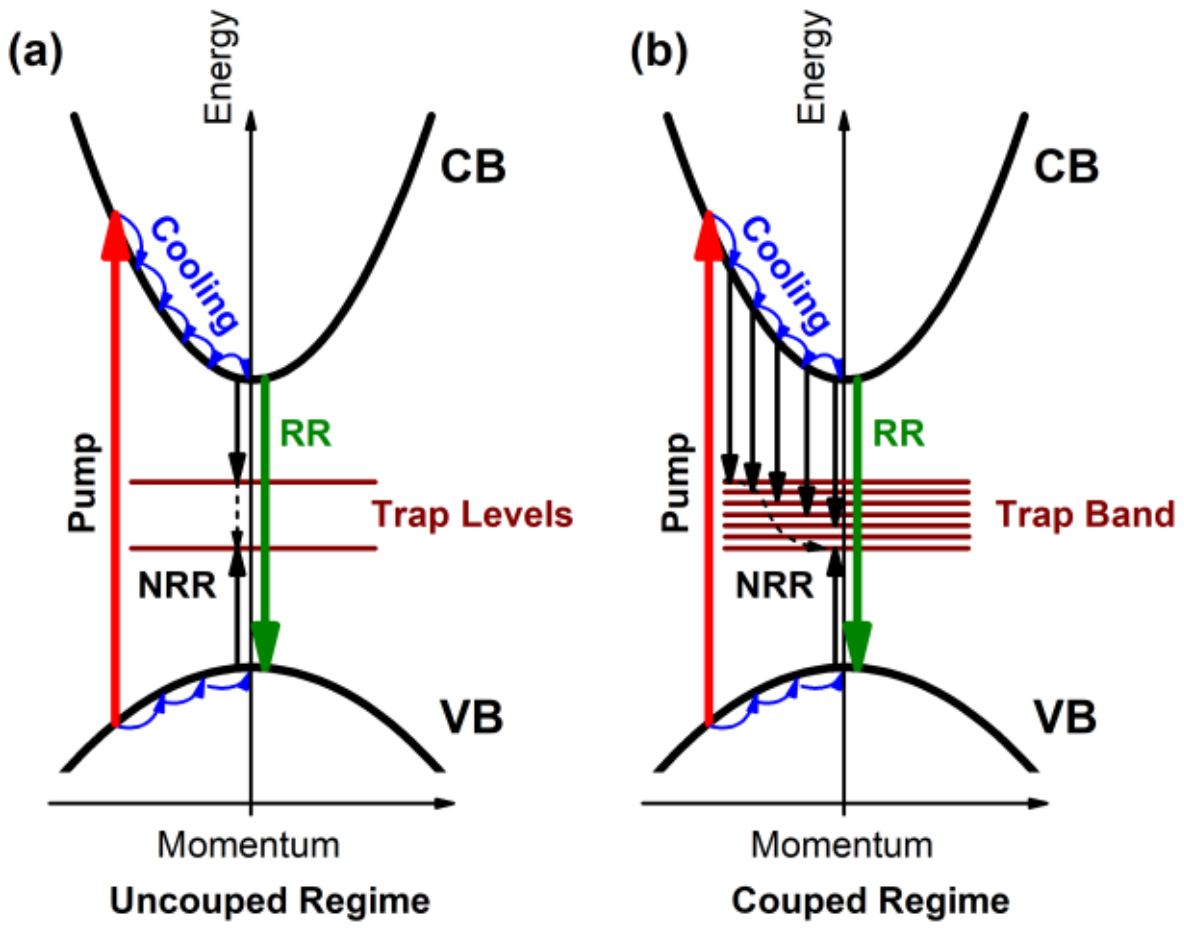

**Figure 5.** Band structure of a semiconductor with a trap band for the uncoupled electron cooling and trapping dynamics (a) and for the regime of their coupling (b). The pumping transition, radiative recombination (RR), and non-radiative recombination involving trap states (NRR) are indicated by the corresponding color arrows. Dashed arrows indicate the further relaxation of trapped electrons and their hopping transport prior to final recombination with holes.

The corresponding contribution to the AB signal, which describes the final stage of carrier cooling and their accumulation near the edges of the conduction and valence bands, followed by a subsequent decrease due to radiative electron-hole recombination, is given by the following expression:

$$\Delta OD^{AB}(n) \propto -\frac{1}{\frac{1}{\frac{G}{(\tau_{e-e})^{-1}}\left(1-e^{-\frac{t}{\tau_{e-LO}}}\right)} + \frac{\left(t-\tau_{D_{fast}}\right)}{\tau_{D_{slow}}}} \,, \tag{26}$$

According to Eq. (11), the overall behavior of the AB signal, which characterizes the initial cooling of carriers toward the edges of the energy bands, followed by their radiative recombination, is described by the sum of Eqs. (19) and (26) [Fig. 3(d)].

It is worth noting that the decay of the AB signal in Eq. (26) is hyperbolic in nature, which indicates a slightly slower decay over time compared to simple exponential decay. Based on this slight difference, and by employing a rate equation analogous to Eq. (24), along with its solution, presented in Eq. (25), a hypothesis was put forward regarding the existence of efficient many-body Auger-type relaxation dynamics. This concerns a process of exciton-exciton annihilation in monolayers of TMDs, which is characterized by a quadratic dependence on the exciton density [14 - 17]. However, although this approach is considered standard for describing radiative electron-hole recombination in polar semiconductors [18 - 22], for reasons mentioned in the Introduction, the existence of such a four-particle process appears questionable at the moderate exciton densities optically generated in TMDs [14 - 17]. Furthermore, it is reported that in most of the samples studied, the decay process driven by exciton-exciton annihilation lasts for several picoseconds, and, consequently, persists somewhat longer than the sub-picosecond carrier relaxation dynamics discussed in this topical review.

### *4.4. Non-radiative carrier recombination*

Although radiative recombination of carriers governs dynamics on longer timescales than their initial cooling, non-radiative recombination can give rise to both short- and slow-decaying components. This behavior is typically viewed as a process involving the rapid trapping of carriers by deep-level defects within the bandgap, followed by their slow non-radiative recombination (the rate constant A in the ABC model) [18 - 22, 63]. However, as noted in Section 2, within the framework of the ABC model, the process of rapid carrier trapping is implicitly included in the SRH process and, consequently, cannot be identified through IQE and PLY measurements. From this perspective, TA spectroscopy is a more effective method for investigating carrier relaxation in polar semiconductors, as it allows for the direct monitoring of the decrease in both carrier energy and carrier density [Eq. (11)]. In the presence of traps, both cooling and trapping processes contribute to the fast-decaying component of the AB signal, though they are characterized by slightly different decay-time constants [8].

In the general case, the dynamics of electron trapping can be described using first-order kinetics as follows [10]:

$$\frac{dn_0}{dt} = -R_{trap} n_0 \tag{27}$$

with a trapping rate independent of carrier density

$$R_{trap} = \left(\tau_{trap}\right)^{-1} = \upsilon \sigma_{trap} N_{trap} \quad , \tag{28}$$

where $\tau_{trap}$ is the corresponding effective trapping time, $\upsilon$ is the electron thermal velocity, $N_{trap}$ is the trap concentration, which is assumed to be $N_{trap} \gg n_0$, and $\sigma_{trap}$ is the electron capture cross-section, which is independent of $N_{trap}$. By analogy with the cooling dynamics of carriers, the dynamics of their thermalization and subsequent trapping can be described by a system of two rate equations: Eqs. (1) and (27). This behavior indicates that the carrier trapping process can influence the thermalization of the electron-hole plasma and compete with the carrier cooling dynamics described in Section 4.1. Thus, the carrier trapping dynamics manifest both during the rise of the AB signal and at the initial stage of its decay [10]. Accordingly, the rise-time constant $\tau_R = \tau_{e-e}^{trap}$ characterizes the thermalization of electron-hole plasma but in the presence of the traps. This value may vary slightly compared to trap-free samples, depending on the trap concentration and the density of pump-excited carriers [10].

According to Eq. (28), carriers with higher energy (and, consequently, higher velocity) are trapped with higher efficiency. However, since the electron capture cross-section in LT-GaAs, for example, decreases much more sharply as the carrier energy (velocity) increases ($\sigma_{trap} \propto 1/\upsilon^4$) [4], the electron trapping rate becomes negligibly small for higher energy electrons. This approach involves using a Coulomb potential approximation for each trap and is consistent with the general trend, whereby, for a defect-mediated non-radiative process to occur, carriers must first lose excess momentum and energy [8] [Figs. 4(a) and 5(a)].

This requirement introduces a selection rule for defect-mediated non-radiative transitions that depends significantly on several parameters included in Eq. (28). This selection rule for non-radiative recombination is analogous to the rule for radiative recombination, according to which the momentum conservation condition must be satisfied for optical transitions to occur [45]. However, for a non-radiative process, this limitation can be overcome by increasing the concentration of traps. As will be shown in the next section, this behavior is associated with the formation of an energy band of traps and is a key factor underlying the sub-picosecond relaxation of carriers in polar semiconductors at high trap concentrations.

In general, the selection rule for defect-mediated non-radiative recombination implies that the processes of initial carrier cooling and their trapping occur sequentially. Accordingly, the dynamics of carrier cooling followed by trapping should be described by the modified Eq. (14), rather than by Eq. (27). The corresponding solution is as follows [Fig. 4(a)]:

$$n(t) = \frac{G}{\left(\tau_{e-e}^{trap}\right)^{-1}} \left(1 - e^{-\frac{t}{\tau_{e-e}^{trap}}}\right) e^{-\frac{t}{\tau_{D_{fast}}^{trap}}} \; , \tag{29}$$

which is analogous to Eq. (17), but with modified parameters: $\tau_R = \tau_{e-e}^{trap}$ and

$$\tau_{D_{fast}}^{trap} = \mathrm{K}\tau_{e-LO} + \tau_{trap}. \tag{30}$$

Since the trapping process by deep-level defects typically requires the emission of the minimum possible number of phonons [79], it is expected to occur over very short time intervals (down to a few picoseconds) [8, 17]. The sum in Eq. (30) implies that, within the framework of the traditional approach to describing carrier relaxation in polar semiconductors [8], the processes of cooling and trapping proceed independently and sequentially [Fig. 5(a)]. The corresponding AB signal amplitude has the following form:

$$\Delta OD^{AB}(E) \propto -\frac{G}{\left(\tau_{e-e}^{trap}\right)^{-1}} \left(1 - e^{-\frac{t}{\tau_{e-e}^{trap}}}\right) e^{-\frac{t}{\tau_{D_{fast}}^{trap}}} \; . \tag{31}$$

The slow-decaying component of defect-mediated non-radiative recombination is described by the following two rate equations:

$$\frac{dn_{trap}}{dt} = R_{cool} n_0 - R_{trap} n_{trap} \tag{32}$$

$$\frac{dn}{dt} = -An \, , \tag{33}$$

where Eq. (32) accounts for the density of electrons trapped at structural defects or impurities ($n_{trap} \ll N_{trap}$), whereas Eq. (33) describes their non-radiative recombination with free or trapped holes [63], where A represents the rate constant in the ABC model [18 - 22]. Accordingly, these rate equations describe the relaxation of trapped carriers, including local charge separation at interfaces. Under such conditions, spatially separated carriers persist during the hopping transport process until the moment of their final non-radiative recombination [Fig. 5(a)]. Thus, the rate of non-radiative recombination and the corresponding decay-time constant $\tau_{nr}$, defined in Eq. (8), depend on several parameters, such as the concentration of traps, their energetic position within the bandgap, and the efficiency of hopping transport.

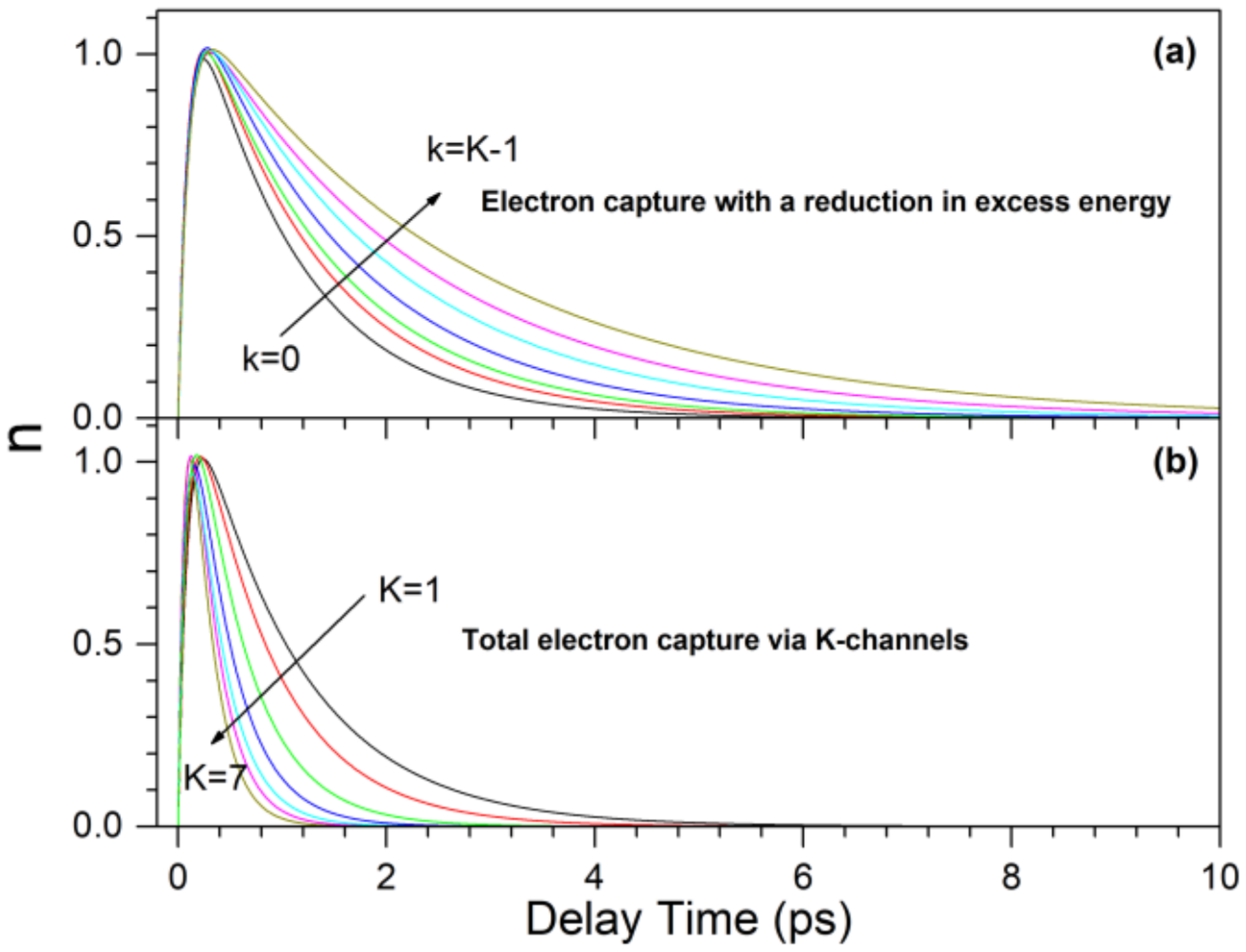

**Figure 6.** Modeled normalized electron relaxation traces accounting for the coupling between cooling and trapping dynamics with reduction in excess energy due to emission of k LO-phonons (a), and the overall electron trapping dynamics across K parallel channels (b). The decay-time constant for $k = 0$ and $K = 1$ is 1.0 ps.

The corresponding solution to the system of rate equations describing defect-mediated non-radiative recombination [Eqs. (1), (32), and (33)] is as follows:

$$n(t) = \frac{GR_{cool}}{R_{trap}\left(\tau_{e-e}^{trap}\right)^{-1}} \left(1 - e^{-\frac{t}{\tau_{e-e}^{trap}}}\right)\left(1 - e^{-\frac{t-\tau_{D_{fast}}}{\tau_{trap}}}\right) e^{-\frac{t-\tau_{D_{fast}}}{\tau_{D_{slow}}}}, \tag{34}$$

where the factor $\left(1 - e^{-\frac{t}{\tau_{e-e}^{trap}}}\right)$ can be approximated by unity, since $\tau_{e-e}^{trap} \ll \tau_{trap}$, $\tau_{D_{slow}} = \tau_{nr}$, and where, similarly to radiative recombination, the integration was performed over the interval from $\tau_{D_{fast}}$ to $t$ to satisfy the selection rule for non-radiative recombination [Fig. 4(b)]. The corresponding carrier-density-dependent AB contribution of defect-mediated non-radiative recombination has the following form:

$$\Delta OD^{AB}(n) \propto -\frac{GR_{cool}}{R_{trap}\left(\tau_{e-e}^{trap}\right)^{-1}} \left(1 - e^{-\frac{t-\tau_{D_{fast}}}{\tau_{trap}}}\right) e^{-\frac{t-\tau_{D_{fast}}}{\tau_{D_{slow}}}}. \tag{35}$$

Thus, the overall relaxation dynamics of carriers within defect-mediated non-radiative recombination involve their cooling, trapping by structural defects or impurities, and non-radiative recombination, processes described by Eqs. (29) and (34) [Fig. 4(c)]. Accordingly, the total AB signal amplitude is determined by the sum of two contributions described by Eqs. (31) and (35) [Fig. 4(d)], thereby remaining within the framework of Eq. (11).

It is worth noting here that the typical carrier density generated by pumping in TA experiments on low-dimensional layered semiconductors usually does not exceed $10^{19}$ $cm^{-3}$. As noted in Section 2, at such carrier densities, all defect-mediated Auger-type non-radiative recombination processes are expected to be inefficient.

### *4.5. Coupling between the dynamics of carrier cooling and carrier trapping*

Summarizing the points made in the preceding sections, it should be noted that, despite differences in the nature of the selection rules for radiative and non-radiative transitions, in both cases, pump-excited carriers must first cool to the band edges before undergoing radiative recombination or trapping and non-radiative recombination [Fig. 5(a)]. This requirement reflects the traditional view of carrier cooling and trapping in polar semiconductors and assumes that carrier dynamics on sub-picosecond timescales should be determined solely by the cooling process [8]. Furthermore, the excess energy of the carriers must be sufficiently low to ensure only a small number of successive scattering events involving LO-phonons. In contrast, if the excess energy of the carriers is high, for example, in $Bi_2Se_3$ ($E_g = 0.3$ eV) upon near-IR or Vis pumping, the electron cooling process can last up to 3 - 4 picoseconds [6, 7].

The situation changes radically for systems characterized by a high concentration of trapping centers ($\geq 10^{20}$ $cm^{-3}$). Under these conditions, the selection rule for non-radiative recombination ceases to apply, because the concentration of traps is high enough for their Coulomb potentials to overlap and become partially screened, forming a trap band. As a result, the capture cross-section for isolated traps turns out to be averaged, which renders it invariant with respect to the electron velocity. Nevertheless, the velocity of the electrons remains the sole parameter characterizing the rate of their trapping, since it is precisely this velocity that determines the effective volume of interaction between the electrons and a macroscopic system of traps per unit of time.

In many polar semiconductor systems, this behavior leads to decay times on the order of a fraction of a picosecond, which is shorter than the characteristic cooling times of carriers [1 - 4, 9 - 13]. Moreover, the effective relaxation time of electrons in the sub-picosecond range can decrease as the excess electron energy relative to the conduction band edge increases [9]. Furthermore, in some systems, electron relaxation in the sub-picosecond range is observed as the electron density increases within the range where Auger-type effects are still negligible ($<10^{19}$ $cm^{-3}$) [10]. These observations are inconsistent with the traditional carrier cooling mechanism and point to specific conditions under which sub-picosecond carrier relaxation manifests itself.

These unusual trends can be explained by considering the coupling between electron cooling and electron trapping within the trap band. This coupling implies that electron trapping can occur at any energy during the cooling process, as well as at any energy within the energy band of the traps [Fig. 5(b)]. The existence of a trap band can be demonstrated by the appearance of an AB signal at energies lower than the bandgap width. This signal arises because of the dynamics of trapped electrons and their blocking effect (analogous to Pauli blocking) during the direct population of these states by electrons excited from valence band states. Such AB signals have been observed in systems with a high concentration of traps, both within the bulk of semiconductors (LT-GaAs films [49]) or on their surfaces (GaN/InGaN nanodisk arrays [50]).

Since deep traps capture free electrons via multiphonon emission, a process in which an electron’s excess energy is converted into LO-phonons [79], and because the cooling process of free electrons also proceeds through the emission of LO-phonons (Section 4.1), the coupling between cooling and trapping processes points to their self-consistent nature. This condition implies that a multiphonon process of the lowest possible order must be involved in the overall relaxation process, since the rate of such a process decreases exponentially as the number of participating phonons increases. Accordingly, electrons with the highest energy should be trapped into the state that possesses the highest energy within the trap band. Further relaxation of such trapped electrons occurs via hopping transport, which leads to slow-decaying dynamics. Accordingly, in the case of a multiphonon process of a given order, electrons with lower energy, for example, those that have undergone partial relaxation due to the emission of a single LO-phonon, should be captured into deeper states within the trap band [Fig. 5(b)].

The discrete nature of energy changes during the electron cooling process, combined with the discreteness of energy levels within the trap band, makes it possible to implement independent (parallel) electron capture channels. These parallel channels can act simultaneously, and their number is determined by the energy width of the trap band, the excess energy of pump-excited electrons, as well as the energies of LO-phonons.

As discussed above, in the case of a sequential relaxation process, the total relaxation time represents the sum of the decay-time constants of the individual relaxation processes [Eqs. (18) and (30)] [6, 23]. Conversely, in the case of parallel relaxation processes, the rates of the individual relaxation processes must be summed to determine the total relaxation time [Eq. (8)] [45, 80]. Thus, if there is a coupling between the cooling dynamics and the trapping dynamics, the overall relaxation can still be described by Eq. (27), in which the trapping rate [Eq. (28)] is replaced by:

$$R_{trap} = \sum_{k=0}^{\mathrm{K}-1} \upsilon_k \, \sigma_{trap} N_{trap} \quad , \tag{36}$$

where

$$\upsilon_k = \sqrt{\frac{2(E - kh\nu_{LO})}{m^*}} \tag{37}$$

is the electron thermal velocity for different carrier energies depending on the number of electron scattering events by LO-phonons occurred ($k = 0, 1, \ldots \mathrm{K} - 1$).

Since in this case the trapping rate changes solely due to the electron velocity, this can be generalized as follows:

$$R_{trap} = \sum_{k=0}^{\mathrm{K}-1} a_k \upsilon_0 \, \sigma_{trap} N_{trap} \tag{38}$$

where $a_k = \sqrt{1 - \frac{k}{\mathrm{K}}}$ are partial coefficients accounting for the change in the electron trapping rate upon the emission of each successive LO-phonon and $\upsilon_0$ is the initial thermal velocity of electrons. This behavior implies that more energetic electrons are captured more efficiently, even though the order of the multiphonon process remains the same for all electron capture channels [Fig. 5(b)].

The solution to Eq. (27) with $R_{trap}$ of the form of Eq. (38) is identical to Eq. (29), nevertheless, the value of $\tau_{D_{fast}}^{trap}$ is defined in accordance with Matthiessen's rule [80]:

$$\frac{1}{\tau_{D_{fast}}^{trap}} = \sum_{k=0}^{\mathrm{K}-1} \frac{1}{\tau_{D_k}} \quad , \tag{39}$$

where

$$\tau_{D_k} = \frac{1}{\sqrt{\frac{2(E - kh\nu_{LO})}{m^*}} \sigma_{trap} N_{trap}(E)} = \frac{\tau_{D_0}}{a_k} \; . \tag{40}$$

Consequently, $\tau_{D_k}$ increases with the number of electron scattering events by LO-phonons occurred before trapping ($k = 0, 1, \ldots \mathrm{K} - 1$) [Fig. 6(a)]. In other words, the relaxation of free electrons due to their trapping slows down with each successive reduction in carrier energy caused by LO-phonon emission.

On the other hand, Eq. (39) can be rewritten using the Riemann sum limit:

$$\frac{1}{\tau_{D_{fast}}^{trap}} = \frac{1}{\tau_{D_0}} \sum_{k=0}^{\mathrm{K}-1} a_k = \frac{1}{\tau_{D_0}} \sum_{k=0}^{\mathrm{K}-1} \sqrt{1 - \frac{k}{\mathrm{K}}} \approx \frac{1}{\tau_{D_0}} \frac{2}{3} \mathrm{K} \; . \tag{41}$$

Thus, $\tau_{D_{fast}}^{trap}$ is inversely proportional to the total number of LO-phonon scattering events occurred. Accordingly, the total decay time of the fast-decaying component decreases as the number of scattering events involving LO-phonons increases and, consequently, as the excess electron energy (and the resulting number of electron capture channels) increases [Fig. 6(b)]. This type of behavior was directly observed using time-resolved two-photon photoemission spectroscopy on layered 2H-$MoS_2$ [9].

Another feature of this coupling is that the number of actual electron capture channels increases with the density of pump-excited electrons. This behavior is due to the saturation and progressive filling of lower-energy states within the trap band as the electron density increases. Accordingly, at low electron densities, high-energy electrons are trapped primarily by those traps that are located closest to the conduction band edge (traps with higher energy). As the density of electrons increases, electrons with progressively lower energies begin to participate in the process of being trapped into lower-energy trap states [Fig. 6(b)]. Finally, at high electron densities, all of them participate in the trapping process, interacting with all available traps within the energy range of the trap band. This effect manifests as a reduction in the relaxation time of electrons to the sub-picosecond range as their density increases. This phenomenon was demonstrated for Mn-doped $Bi_2Se_3$ through pump-probe reflectivity measurements as the Mn concentration was increased to ~$10^{20}$ $cm^{-3}$ (Fig. 1) [10].

Although the latter behavior resembles an Auger-like effect, it can be switched to a regime of ordinary relaxation (in which the carrier relaxation time increases with increasing carrier density) by reducing the trap concentration, while keeping the density of pump-excited electrons constant. This trend unequivocally proves that this effect has nothing in common with Auger-type effects.

## 5. Conclusions

In summary, we have presented the most typical experimental data on sub-picosecond carrier relaxation obtained using various versions of pump-probe technique for a range of polar semiconductor systems. We also examined all aspects of carrier relaxation typically observed in ultrafast TA spectroscopy of polar semiconductors, including thermalization, the Fröhlich cooling mechanism, trapping by defects or impurities, and the dynamics of radiative and non-radiative recombination within the framework of the ABC model.

The main conclusions are as follows:

(i) The dynamics of carrier trapping are rarely observable independently through measurements of internal quantum efficiency (IQE) and photoluminescence yield (PLY), methods typically used within the framework of the ABC model. The reason for this is that, at low concentrations of trapping centers, the processes of carrier cooling and trapping typically occur sequentially, with the characteristic timescales of these processes being significantly shorter than the time required for radiative or non-radiative recombination.

(ii) The emergence of a sub-picosecond electron relaxation timescale in polar semiconductors at high trap concentrations ($\geq 10^{20}$ $cm^{-3}$) is determined by the coupling between electron cooling and electron trapping dynamics.

(iii) Observing the sub-picosecond relaxation of electrons in polar semiconductors requires a high concentration of traps, which facilitates the formation of a trap band and renders the capture cross-section invariant with respect to electron velocity.

(iv) The existence of coupling implies that electron trapping can occur at any energy during the cooling process, as well as at any energy within the energy band formed by the traps.

(v) The discrete nature of energy changes during cooling and trapping lead to the formation of independent (parallel) electron capture channels. The trap band must be sufficiently wide to allow for the existence of such parallel channels.

(vi) Although each channel is characterized by picosecond relaxation dynamics, the AB signal can exhibit sub-picosecond decay when all electron capture channels act simultaneously. As a result, the initial relaxation time of pump-excited electrons decreases to the sub-picosecond range as the number of actual capture channels increases, and, consequently, as either the excess electron energy or the electron density rises.

(vii) The strong dependence on the density of pump-excited electrons reflects a dynamic in which, at low densities, predominantly high-energy electrons undergo trapping, whereas as the density increases, lower energy electrons progressively participate in the trapping process within the trap band. Finally, at high electron density, all electrons participate in the trapping regardless of their excess energy.

(viii) The reduction of the AB-signal decay time to the sub-picosecond range, observed upon increasing the excess electron energy or the electron density, can be regarded as a characteristic sign of the coupling between electron cooling and trapping dynamics.

(ix) The reduction in carrier relaxation time reflects the general principle that the resultant decay time for parallel processes is typically shorter than the decay time of each individual constituent process.

(x) The carrier dynamics, involving parallel capture channels, is the opposite of that predicted when considering only carrier cooling via the sequential emission of LO-phonons.

(xi) The concept of the coupling between cooling and trapping dynamics makes it possible to resolve contradictions concerning the sub-picosecond timescale of carrier relaxation in low-dimensional layered semiconductors. Given the extended nature of surface traps in these systems, this type of coupling can also be used to describe the ultrafast relaxation of carriers in heterostructures based on 2D semiconductors.

(xii) At typical carrier densities generated by optical pumping in TA experiments on low-dimensional layered semiconductors, all Auger-type non-radiative recombination processes prove to be inefficient. Given the similar dependence on the density of pump-excited carriers, Auger-like effects can be confused with the effect arising from the coupling between carrier cooling and carrier trapping dynamics.

## Notes

The authors declare no competing financial interest.